\documentclass[a4paper,11pt]{article}

\usepackage{subcaption}
\usepackage{standalone}
\usepackage{pgfplots}
\pgfplotsset{compat=1.16}

\usepackage{jheppub} 
\usepackage{derivative}

\usepackage{amssymb}
\usepackage{slashed}

\usepackage{iftex}
\ifLuaTeX
\usepackage{fontspec} 
\else
\usepackage[utf8]{inputenc} 
\usepackage[LGR,T1]{fontenc} 
\usepackage{textgreek}
\fi

\usepackage{csquotes}
\usepackage{float}
\usepackage{xcolor}
\usepackage{cancel}
\usepackage{bm}
\usepackage[shortlabels]{enumitem} 
\usepackage{listings} 
\usepackage{mathtools}
\usepackage{cleveref}
\usepackage{ytableau}
\usepackage{comment}
\usepackage{amstext} 
\usepackage{lineno}
\usepackage{nicematrix}
\usepackage{xspace} 

\newcommand{\dotwo}{\tfrac{d}{2}}

\def\tr{\mathop{\rm tr}\nolimits}

\def\bbra{{\langle\kern-2.5pt\langle}}
\def\kket{{\rangle\kern-2.5pt\rangle}}
\def\Bbra{{\Big\langle\kern-3.5pt\Big\langle}}
\def\Kket{{\Big\rangle\kern-3.5pt\Big\rangle}}

\DeclarePairedDelimiterX\braket[2]{\langle}{\rangle}{#1\,\delimsize\vert\,\mathopen{}#2}
\DeclarePairedDelimiter\expval{\langle}{\rangle}

\newcommand   \lptl{\raise .8ex\hbox{$^\leftarrow$} \hspace{-9pt} \partial}
\newcommand   \lrptl{\raise .8ex\hbox{$^\leftrightarrow$} \hspace{-9pt} \partial}

\newcommand   \SU    {\mathrm{SU}}

\newcommand{\be}{
  \begin{equation}
  \begin{aligned}
}
\newcommand{\ee}{
  \end{aligned}
  \end{equation}
}

\makeatletter
\DeclareRobustCommand\bea{\@ifnextchar[{\@@bea}{\@bea}}
\def\@@bea[#1]#2\eea{\begin{subequations}\begin{align}#2\end{align}\label{#1}\end{subequations}}
\def\@bea#1\eea{\begin{subequations}\begin{align}#1\end{align}\end{subequations}}
\makeatother

\usepackage{tikz}
\usepackage[compat=1.1.0]{tikz-feynman}
\usepackage{silence} 
\usepackage{array}   
\newcolumntype{L}{>{$}l<{$}} 
\makeatletter
\edef\savedcodes{\catcode`\noexpand\_=\the\catcode`\_}
\edef\@tempa{\csname opt@newtxmath.sty\endcsname}
\def\@tempb{{subscriptcorrection}}
\expandafter\expandafter\expandafter
  \in@\expandafter\@tempb\expandafter{\@tempa}
\ifin@
  \catcode`\_=12 %
\fi
\makeatother
\usepackage{tensor}
\savedcodes

\title{Sphere free energy of conformal QED at order $1/N_{f}$ }

\author[\Delta]{Ludo Fraser-Taliente,}
\author[\Delta]{Grigory Tarnopolsky}

\affiliation[\Delta]{Department of Physics, Carnegie Mellon University, Pittsburgh, Pennsylvania}

\emailAdd{lfrasert@andrew.cmu.edu}
\emailAdd{gtarnopo@andrew.cmu.edu}

\abstract{We compute the sphere free energy of conformal Quantum Electrodynamics (QED) in arbitrary dimension $d$ up to order $1/N_{f}$, where $N_{f}$ is the number of massless four-component
Dirac fermions. The coefficient of the $1/N_{f}$ term is simply $F_{1} = C_{J1}/4$, where $C_{J1}$ is the coefficient of the $1/N_{f}$ correction to the two-point flavor current correlator. To obtain this result, we evaluate the Feynman integrals directly on the sphere using the Mellin-Barnes representation. To regularize the theory, we introduce an infinitesimal shift $\delta$ in the exponent of the induced photon propagator and explain how to implement this conventional large-$N$ regularization on the sphere. }


\newcommand{\spinid}{\textbf{1}}

{
}

\usepackage{empheq} 

\tikzset{
  sigma/.style={dashed, thick},
  phi/.style={solid, line width=1pt},
}

\pgfmathsetmacro\MathAxis{height("$\vcenter{}$")} 

\begin{document}
\maketitle
\flushbottom

\section{Introduction and Summary}
Theoretical studies of Quantum Electrodynamics (QED) with $N_{f}$ massless four-component Dirac fermions in $d<4$ dimensions show that, when $N_{f}$ exceeds some critical value $N_{f}^{\textrm{crit}}$, the theory flows in the infrared (IR) to a Conformal Field Theory (CFT), called conformal QED$_{d}$ \cite{Appelquist:1981vg, Appelquist:1988sr, Moshe:2003xn}.

In $d=4-\epsilon$, one can show that the one-loop QED  $\beta$ function has a weakly coupled IR fixed point for every $N_{f}$ \cite{Moshe:2003xn}. In $d=3$,  early work \cite{ Appelquist:1988sr} on the large-$N_{f}$ Schwinger-Dyson gap equation suggested that dynamical mass generation and, as a result, spontaneous chiral-symmetry breaking in QED$_{3}$ take place for $N_{f}\leq N_{f}^{\textrm{crit}}$, where $N_{f}^{\textrm{crit}} = 32/\pi^2 \approx 3.24$ (see \cite{Pisarski:1984dj, Appelquist:1985vf, Appelquist:1986fd} for earlier studies). In this case, the enhanced $SU(2N_{f})$ global symmetry is broken down to $SU(N_{f})\times SU(N_{f})\times U(1)$. Since this early work, a variety of  approaches have been used to determine the value of $N_{f}^{\textrm{crit}}$ more precisely. These include the computation of the dimensions of the four-fermion operators using the $d=4-\epsilon$ expansion \cite{DiPietro:2015taa, DiPietro:2017kcd, Beneke:1995qq} and the large-$N_{f}$ expansion \cite{Kaveh_2005, Chester:2016ref}, the functional renormalization group analysis of four-fermion interactions \cite{Braun:2014wja}, the anomalous dimensions of monopole operators \cite{Pufu:2013vpa}, the computation of the coefficient  $C_{T}$ of the two-point function of the stress-energy tensor \cite{Giombi:2016fct}, and the conformal bootstrap approach  \cite{Chester:2016wrc, Albayrak:2021xtd, He:2021sto,  Li:2021emd}.   Most of these results are summarized and discussed in a recent review \cite{Metayer:2023lay}. Finally, in $d=2$, this theory is the multiflavor Schwinger model \cite{Schwinger:1962tp}, which in the IR is described by the level-$1$ $SU(2N_{f})$ Wess-Zumino-Witten (WZW) model with central charge $c=2N_{f}-1$ \cite{Witten:1983ar, Gepner:1984au, Affleck:1985wa}.  

An important quantity that characterizes a CFT in $d=3$ is the universal part of the free energy $F = -\log Z_{S^{3}}$ of the theory on a three-dimensional sphere $S^{3}$ \cite{Jafferis:2011zi, Klebanov:2011gs}, which we simply call the sphere free energy. At the critical point, it is equal, up to a sign, to the universal part of the entanglement entropy across a circle \cite{Myers:2010xs, Casini:2011kv}. The sphere free energy $F$ serves as a measure of the degrees of freedom and obeys the $F$-theorem, which states that $F$ decreases along the Renormalization Group (RG) flow between two fixed points, so that  $F_{\textrm{UV}}>F_{\textrm{IR}}$. A proof of the $F$-theorem, based on its connection to the entanglement entropy, is given in \cite{Casini:2012ei, Liu:2012eea, Casini:2023kyj}. The sphere free energy of conformal QED$_{3}$ was computed using the $1/N_{f}$ expansion  up to order $N_{f}^{0}$  in \cite{Klebanov:2011td} and later, using an indirect approach,  up to order $1/N_{f}$ in \cite{DiPietro:2019hqe}, with the result  
\begin{align}
F_{\textrm{QED}} = N_{f}\left(\frac{\log(2)}{2}+\frac{3\zeta_3}{4\pi^{2}}\right)+\frac{1}{2}\log\left(\frac{\pi N_{f}}{4}\right) + \left(\frac{46}{9\pi^2}-\frac{1}{2}\right)\frac{1}{N_{f}}+ \mathcal{O}(1/N_{f}^2)\,. \label{FQED3Nfans}
\end{align}
One can consider the inequality $F_{\textrm{UV}}>F_{\textrm{QED}}$ between the UV theory, which consists of  $N_{f}$ free fermions decoupled from a free Maxwell field, and the IR theory, which is conformal QED$_{3}$.  In this case, the inequality is trivially satisfied: Maxwell theory is not conformal in $d\neq 4$ \cite{El-Showk:2011xbs}, and its divergent contribution makes   $F_{\textrm{UV}}$ infinite \cite{Klebanov:2011td, Solodukhin:2012jh, Agon:2013iva}. A nontrivial constraint follows from comparing conformal QED$_{3}$ with the symmetry-broken phase, whose sphere free energy is $F_{\textrm{SB}}= (2N_{f}^2 + 1)F_{b}$, where $F_{b}=\log(2)/8 - 3\zeta_3/(16\pi^2)$ is the sphere free energy of a conformal free scalar field in $d=3$. Assuming that, for $N_{f}\leq N_{f}^{\textrm{crit}}$, conformal QED$_{3}$ can flow to the symmetry-broken phase, the $F$-theorem requires $F_{\textrm{QED}}>F_{\textrm{SB}}$ \cite{Grover:2012sp}, which gives the bound $N_{f}^{\textrm{crit}}\lesssim 4.4$ \cite{Giombi:2015haa}. This bound was initially obtained using both the large-$N_{f}$ free energy up to order $N_{f}^{0}$ and  the $\epsilon$-expansion. It is essentially unchanged by the next term, of order $1/N_{f}$, in (\ref{FQED3Nfans}), since this correction turns out to be very small \cite{DiPietro:2019hqe}.

It was realized in \cite{Giombi:2014xxa} that one can consider the sphere free energy $F(d) = -\log Z_{S^{d}}$ on the Euclidean sphere $S^{d}$ of radius $R$ in an arbitrary continuous dimension $d$. In $d=4$, one obtains $F=a \log R +\dots$, where $a$ is the Weyl anomaly coefficient, which decreases along the RG flow, i.e., it obeys the $a$-theorem  \cite{Cardy:1988cwa, Komargodski:2011vj, Komargodski:2011xv}.  In $d=2$, one finds $F = -\frac{c}{3}\log R +\dots$, where $c$ is the Virasoro central charge of a 2D CFT, which, as is well known, obeys the $c$-theorem \cite{Zamolodchikov:1986gt}.
The  quantity $\tilde{F}(d) \equiv -\sin(\pi d/2)F(d)$ is a smooth function of $d$, which  interpolates between the $c$, $F$ and $a$ coefficients as \cite{Giombi:2014xxa}
\begin{align}
\tilde{F}(d=2) = \frac{\pi}{6}c, \quad \tilde{F}(d=3) =F, \quad \tilde{F}(d=4) = \frac{\pi}{2}a\,.
\end{align}
Although quantum field theories in non-integer dimensions are non-unitary \cite{Hogervorst:2015akt}, the sphere free energy $\tilde{F}(d)$ is found to be positive and monotonic along the RG flow in many examples. Moreover, it was recently shown that local CFTs extremize $\tilde{F}$ within families of long-range CFTs \cite{Fraser-Taliente:2026iuj}.  A particularly important application of $\tilde{F}(d)$ is that one can develop its Wilson-Fisher $\epsilon$-expansion and thereby estimate the sphere free energy $F$ in integer dimensions \cite{Giombi:2014xxa, Fei:2015oha}. The $d=4-\epsilon$ expansion of the sphere free energy $\tilde{F}_{\textrm{QED}}(d)$ of conformal QED$_{d}$ was computed in \cite{Giombi:2015haa} up to order $\epsilon^3$.  The sphere free energy of non-Abelian gauge theories was computed using the $\epsilon$-expansion in \cite{DeCesare:2022obt}. 

Remarkably,  for many quantum field theories at criticality, the large-$N$ approach allows one to compute various quantities as series in $1/N$ for arbitrary dimension $d$ \cite{Moshe:2003xn}. This approach is complementary to the $\epsilon$-expansion, where quantities are computed as series in $\epsilon$ for arbitrary $N$.  By considering the double expansion in small $\epsilon$ and $1/N$, one can check that the two expansions agree. However, in general, one has to be careful when applying results obtained for general $d$ across different dimensions, since some quantities defined in a given integer dimension may not be smoothly connected to their counterparts in other dimensions \cite{Zan:2026oyb, Delmastro:2026dpw}. Happily, this issue does not arise for $\tilde{F}_{\textrm{QED}}(d)$: it is in the trivial representation of $\mathrm{O}(d)$, and its perturbative diagrams contain only traces of even numbers of gamma matrices, which do not have these issues.

The large-$N_{f}$ expansion of the sphere free energy $F_{\textrm{QED}}(d)$ of conformal QED$_{d}$ was computed in \cite{Giombi:2015haa} up to order $N_{f}^{0}$. 
In this paper, we compute the next term, $F_1(d)/N_{f}$, for arbitrary $d$. The result is very simple:
\begin{equation}
    F_1(d) = \frac{1}{4} C_{J1}(d),
\end{equation}
where $C_{J1}$, defined in \eqref{CJ1answ}, is the $1/N_{f}$ correction to the flavor current two-point correlator defined in \eqref{eq:SUNcurrent}.
The paper is organized as follows. In Section~\ref{sec:ConformalQED}, we review the large-$N_{f}$ expansion for conformal QED$_{d}$ in flat Euclidean space and introduce a conventional regularization for the theory. In  Section~\ref{sec:ConformalQEDsphere}, we consider  large-$N_{f}$ conformal QED$_{d}$ on the sphere $S^{d}$. Finally, in Section~\ref{sec:CompSphereF}, we compute the sphere free energy of conformal QED$_{d}$ up to order $1/N_{f}$  and obtain our main result (\ref{F1finalRes}).

\section{Conformal \texorpdfstring{QED$_{d}$}{QED\_d} at large \texorpdfstring{$N_{f}$}{N} in Euclidean flat space}
\label{sec:ConformalQED}

The action of QED with $N_{f}$  massless fermions in $d$-dimensional Euclidean flat space is 
\begin{align}
S[\bar{\psi}_{i}, \psi^{i},A_{\mu}] = \int d^{d}x \bigg(\frac{1}{4e^2}F_{\mu\nu}^2-\sum_{i=1}^{N_{f}}\bar{\psi}_{i}\gamma^{\mu}(\partial_{\mu}+ i A_{\mu})\psi^{i}\bigg)\,,
\end{align}
where $A_{\mu}$ is the $U(1)$ gauge field with field strength $F_{\mu\nu}=\partial_{\mu}A_{\nu}-\partial_{\nu}A_{\mu}$, $\psi^{i}$ are four-component complex spinors, and the $4\times 4$ gamma matrices $\gamma^{\mu}$ satisfy $\{\gamma^{\mu}, \gamma^{\nu}\} = 2\delta^{\mu\nu}  \spinid$, with $\tr \spinid=4$. The model has a classical chiral $SU(N_{f})\times SU(N_{f}) \times U(1)$ global symmetry, which is enhanced to $SU(2N_{f})$ flavor symmetry in $d=3$ \cite{Appelquist:1988sr}.

The $1/N_{f}$ expansion\footnote{Throughout this paper, we fix the trace of identity in spinor space to be $\tr\spinid=4$. In the literature, results are often written in terms of the total number of fermion components $N=4N_f$ instead; we have chosen to work in terms of $N_f$ for clarity. One can freely move between them by replacing $N_f \to N/4$; however, the definition of, for example $C_{J1}$ and $F_1$ then changes accordingly.} can be developed by integrating out the fermions to obtain the  effective action for the gauge field 
\begin{align}
S_{\textrm{eff}}[A_{\mu}] = \int d^{d}x \frac{1}{4e^2}F_{\mu\nu}^2 + \frac{N_{f}}{2}\int d^{d}x d^{d}y A_{\mu}(x) K^{\mu\nu}(x,y) A_{\nu}(y) + O(A^3)  \,, \label{Seff1}
\end{align}
where the kernel $K^{\mu\nu}$ is 
\begin{align}
K^{\mu\nu}(x) \equiv -\frac{1}{N_{f}}\langle J^{\mu}(x) J^{\nu}(0)\rangle  = -C_{J0} \frac{\delta^{\mu\nu} - 2 \frac{x^{\mu}x^{\nu}}{x^2}}{(x^2)^{d-1}} , \quad C_{J0} \equiv \tr \spinid \bigg(\frac{\Gamma(\frac{d}{2})}{2\pi^{\frac{d}{2}}}\bigg)^{2}\,, \label{KernelK1}
\end{align}
and $J^{\mu} \equiv i\bar{\psi}_{i}\gamma^{\mu}\psi^{i}$ is the conserved $U(1)$ current.  To compute the two-point function of the current, we used that the fermion propagator is 
\begin{align}
\langle \psi^{i}(x)\bar{\psi}_{j}(0)\rangle =\delta^{i}_{j}S(x)= -\delta^{i}_{j} C_{\psi 0} \frac{\gamma^{\mu}x_{\mu}}{(x^2)^{d/2}} , \quad C_{\psi 0 }  \equiv \frac{\Gamma(\frac{d}{2})}{2\pi^{d/2}}\,. \label{FermPropFlat}
\end{align}
Writing the kernel $K^{\mu\nu}$ in momentum space, one can see that, for $d<4$, the induced non-local kinetic term in (\ref{Seff1})  dominates over the Maxwell term in the low-momentum limit.  Therefore, to describe conformal QED$_{d}$ in the large-$N_{f}$ limit, we can drop the Maxwell term  \cite{Ciuchini:1999wy, Moshe:2003xn, Klebanov:2011td}.

The effective action (\ref{Seff1}) is not regularized, and the Feynman diagrams at each order in the $1/N_{f}$ expansion contain divergences for any spacetime dimension $d$. One of the most convenient ways to regularize a large-$N$ theory at criticality is to shift the power of the induced kernel, $K(x) \to K(x)/(x^2)^{\delta}$. This type of regularization was initially introduced and  analyzed in \cite{Vasiliev:1975mq}.  For gauge models, this regularization was further discussed and used in a variety of works; see, in particular, \cite{Vasiliev:1983jlo, Ciuchini:1999wy}.
Recently, the importance of a careful treatment of such regularized large-$N$ theories was discussed in \cite{ Fraser-Taliente:2025udk}.\footnote{It was shown in \cite{ Fraser-Taliente:2025udk}, in the case of bosonic and fermionic vector models, that counterterms provide additional contributions to the large-$N$ sphere free energies of these models. Previously, these additional terms were guessed but not explained in \cite{Tarnopolsky:2016vvd}.} Using this regularization, we consider the following action for large-$N_{f}$ QED: 
\begin{equation}
\begin{aligned}
S_{\delta}[\bar{\psi}_{i}, \psi^{i},A_{\mu}] = &-\int d^{d}x\sum_{i=1}^{N_{f}}  Z_{\psi}\bar{\psi}_{i}\gamma^{\mu}(\partial_{\mu}+i \mu^{\delta}A_{\mu})\psi^{i} \\
&+ \frac{N_{f}}{2}\int d^{d}xd^{d}y\,  A_{\mu}(x)(K_{\delta}^{\mu\nu}(x,y)-\mu^{2\delta}K^{\mu\nu}(x,y))A_{\nu}(y)\,, \label{regS}
\end{aligned}
\end{equation}
where  $\delta \to 0$ is the regulator, $\mu$ is an arbitrary scale, and 
$Z_{\psi} = 1+z_{\psi,1}/N_{f}+z_{\psi,2}/N^{2}_{f}+\dots$ is the counterterm, which is found using the minimal subtraction scheme and therefore contains only poles in $\delta$. There is no additional counterterm for the gauge field ($Z_{A}=1$) due to the gauge invariance of the theory.  
The kernel $K_{\mu\nu}$ is defined in (\ref{KernelK1}) and the regularized kernel is 
\begin{align}
K_{\delta}^{\mu\nu}(x) \equiv -C_{J0} \frac{\delta^{\mu\nu}-\frac{d-1+\delta}{d-1+2\delta}\frac{2x^{\mu} x^{\nu}}{x^{2}}}{(x^{2})^{d-1+\delta}}\,. \label{KdeltaFlat}
\end{align}
Both kernels are transverse, $\partial_\mu K^{\mu\nu}(x)= \partial_\mu K_{\delta}^{\mu\nu}(x) = 0$, and therefore the regularized action in (\ref{regS}) is  invariant under the gauge transformations
\begin{align}
\psi^{i}(x) \to e^{i \mu^{\delta}\phi(x)} \psi^{i}(x), \quad A_{\mu}(x) \to A_{\mu}(x) - \partial_{\mu}\phi(x) \,.
\end{align}
After fixing the gauge in the regularized action (\ref{regS}), one can develop a large-$N_{f}$ diagrammatic technique, where the photon propagator $D_{\mu\nu}$ is the inverse (on the transverse space) of the regularized kernel $K_{\delta}^{\mu\nu}$ and contains the regulator $\delta$. The last term in the action, proportional to $\mu^{2\delta} K^{\mu\nu}(x,y)$,  cancels all the one-loop fermion bubbles in the Feynman diagrams and can be omitted if we consider only  diagrams without such bubbles. Since in this paper we are interested in computing  the sphere free energy, we need to define the regularized action of  large-$N_{f}$ conformal QED on a sphere, which we do in the next section.

\section{Conformal \texorpdfstring{QED$_{d}$}{QED\_d} at large \texorpdfstring{$N_{f}$}{N\_f} on a sphere}
\label{sec:ConformalQEDsphere}
Now we would like to define the regularized large-$N_{f}$ QED action (\ref{regS}) on a $d$-dimensional round sphere $S^{d}$ of radius $R$. We have 
\begin{equation}
\begin{aligned}
S_{\delta}[\bar{\psi}_{i}, \psi^{i},A_{\mu}] = &-\int d^{d}x \sqrt{g_{x}}\sum_{i=1}^{N_{f}} Z_{\psi}\bar{\psi}_{i}\gamma^{\mu}(x)(\nabla_{\mu}+i \mu^{\delta}A_{\mu})\psi^{i} \\
&+ \frac{N_{f}}{2}\int d^{d}x d^{d}y \sqrt{g_{x}} \sqrt{g_{y}}\,  A_{\mu}(x)(K^{\mu\nu}_{\delta}(x,y)-\mu^{2\delta}K^{\mu\nu}(x,y))A_{\nu}(y)\,.\label{regSsphere}
\end{aligned}
\end{equation}
In stereographic coordinates $x^{\mu}$ the infinitesimal distance on the sphere is  
\begin{align}
ds^{2} = \Omega^{2}(x) \delta_{\mu\nu}dx^{\mu}dx^{\nu}\,, \quad  \Omega(x) \equiv \frac{2R}{1+x^{2}}\,,
\end{align}
where $x^{2} \equiv x^{\mu} x^{\mu}$, so $g_{\mu\nu}(x)=\Omega^{2}(x)\delta_{\mu\nu}$ and we find $\sqrt{g_{x}}=\Omega^{d}(x)$. 
We can obtain the kernel $K^{\mu\nu}(x,y)$ on the sphere using the conformal map from flat space
\begin{align}
&K^{\mu\nu}(x,y) = -C_{J0} e^{\mu}_{a}(x)e^{\nu}_{b}(y) \frac{\Big(\delta^{ab}-\frac{2(x-y)^{a}(x-y)^{b}}{|x-y|^{2}}\Big)}{s(x,y)^{2(d-1)}}\,, \label{Ksphere}
\end{align}
where we introduced the vielbein $e^{\mu}_{a}(x) =\Omega^{-1}(x)\delta^{\mu}_{a}$  and the chordal distance on the sphere:
\begin{align}
s(x,y) = \sqrt{\Omega(x)} \sqrt{\Omega(y)} |x-y| =  \frac{2R|x-y|}{\sqrt{1+x^2}\sqrt{1+y^{2}}}\,.
\end{align}
One can easily check that this kernel is transverse: 
 \begin{align}
\nabla_{\mu}K^{\mu\nu}(x,y) = \frac{1}{\sqrt{g_{x}}}\partial_{\mu}^{x}(\sqrt{g_{x}}K^{\mu \nu}(x,y)) = 0\,.
\end{align}

A similar Weyl map from the plane to the sphere of the regularized kernel $K_{\delta}^{\mu\nu}(x,y)$ in (\ref{KdeltaFlat}) would have $\nabla_{\mu}K_{\delta}^{\mu\nu}(x,y)\neq 0$ and therefore the gauge invariance of the regularized action would be broken. We would like to preserve the gauge invariance of the regularized action on the sphere. Therefore we have to define the regularized kernel $K_{\delta}^{\mu\nu}(x,y)$ on a sphere, such that it satisfies $\nabla_{\mu}K_{\delta}^{\mu\nu}(x,y) =0$.  We proceed using the spectral representation
for the kernel 
\begin{align}
K_{\delta, \mu\nu}(x,y)= \sum_{\ell,m} \sum_{s=0,1}\lambda^{(s) }_{\delta, \ell} Y^{(s)*}_{\mu, \ell m}(x)Y_{\nu, \ell m}^{(s)}(y)\,,
\end{align}
where $Y_{\mu, \ell m}^{(0)}(x)$ are the longitudinal vector spherical harmonics and $Y_{\mu, \ell m}^{(1)}(x)$ are the transverse ones, which satisfy $\nabla^{\mu}Y_{\mu, \ell m}^{(1)}(x)=0$. For the kernel $K_{\delta, \mu\nu}(x,y)$ to be transverse, we must set  $\lambda^{(0)}_{\delta, \ell}=0$, so 
\begin{align}
K_{\delta, \mu\nu}(x,y)= \sum_{\ell,m} \lambda^{(1)}_{\delta, \ell} Y^{(1)*}_{\mu, \ell m}(x)Y_{\nu, \ell m}^{(1)}(y)\,, \label{KsphereReg}
\end{align}
and for $\lambda_{\delta, \ell}^{(1)}$ we choose the expression 
\begin{align}
\lambda_{\delta, \ell}^{(1)} = -C_{J0}\frac{\pi^{d/2}(\Delta-1)\Gamma(\frac{d}{2}-\Delta)}{\Gamma(\Delta+1)}(2R)^{d-2\Delta}\frac{\Gamma(\ell +\Delta)}{\Gamma(\ell+d-\Delta)} \,, \label{lambdaReg}
\end{align}
with $\Delta = d-1+\delta$. Equation (\ref{lambdaReg}) gives the transverse eigenvalues of the two-point function of a spin-1 primary operator of conformal dimension $\Delta$ (including the factor $-C_{J0}$) \cite{Giombi:2015haa}.
For $\delta = 0$ the kernel (\ref{KsphereReg}) with (\ref{lambdaReg}) exactly coincides with $K_{\mu\nu}(x,y)$ in (\ref{Ksphere})\footnote{For $\delta \neq 0$, we note that the flat space limit of the kernel (\ref{KsphereReg}) with eigenvalues (\ref{lambdaReg})  is equal to (\ref{KdeltaFlat}) multiplied by an overall factor
\begin{equation*}
    \frac{(\Delta-1)(2\Delta-d+1)}{\Delta(2\Delta-d)}= 1+O(\delta).
\end{equation*}
This factor can be absorbed into a finite redefinition of $\mu$ by rescaling $A$, so the minimal-subtraction counterterms are the same on the sphere and in flat space.
}. 
The degeneracies of the eigenvalues $\lambda^{(1)}_{\delta,\ell}$ are 
\begin{align}
n_{\ell}^{(1)}  = \frac{\ell (d+\ell -1)(d+2\ell -1)\Gamma(d+\ell -2)}{\Gamma(d-1)\Gamma(\ell +2)}\,, \quad \ell \geq 1\,.
\end{align}
In dimensional regularization, these satisfy $\sum_{\ell=1}^{\infty} n_{\ell}^{(1)} = 1$ \cite{Giombi:2015haa}.
Indeed, throughout, all such power-divergent sums and integrals are defined by analytic continuation in $d$; and, in particular, the regularization $\delta \to 0$ is removed at generic $d$.

After defining the regularized kernel (\ref{KsphereReg}) we are ready to compute the sphere free energy using the regularized action (\ref{regSsphere}). 

\section{Sphere free energy of conformal \texorpdfstring{QED$_{d}$}{QED\_d} at large \texorpdfstring{$N_{f}$}{N\_f}} 
\label{sec:CompSphereF}
The sphere free energy of conformal QED$_{d}$ is defined as \cite{Klebanov:2011td, Giombi:2015haa}
\begin{align}
F_{\textrm{QED}}(d) = -\log Z, \quad Z = \frac{1}{\textrm{vol}(G)} \int D\psi^{i} D\bar{\psi}_{i} DA_{\mu} e^{-S_{\delta}[\bar{\psi}_{i}, \psi^{i},A_{\mu}] }\,, \label{Zsphere1}
\end{align}
where $\textrm{vol}(G)$ is the volume of the group of gauge transformations. 
Integrating out the fermions in (\ref{Zsphere1}) we see that the contribution from $Z_\psi$ vanishes in dimensional regularization \cite{Fraser-Taliente:2025udk}, and we find
\begin{equation}
\begin{aligned}
Z =& \frac{1}{\textrm{vol}(G)} \int DA_{\mu} \exp\bigg(N_{f}\textrm{Tr}\log(\gamma^{\mu}(x)(\nabla_{\mu} +i\mu^{\delta}A_{\mu})) \\
&- \frac{N_{f}}{2}\int d^{d}x d^{d}y \sqrt{g_{x}} \sqrt{g_{y}}\, A_{\mu}(x)(K^{\mu\nu}_{\delta}(x,y)-\mu^{2\delta}K^{\mu\nu}(x,y))A_{\nu}(y)\bigg)\,.
\end{aligned}
\end{equation}
Expanding $\textrm{Tr}\log(\gamma^{\mu}(\nabla_{\mu} +i\mu^{\delta}A_{\mu}))$ in powers of $A_{\mu}$ we find for the QED sphere partition function 
\begin{equation}
\begin{aligned}
Z =& \frac{(Z_{f}(\tfrac{d-1}{2}))^{N_{f}}}{\textrm{vol}(G)} \int DA_{\mu} \exp\bigg(- \frac{N_{f}}{2}\int d^{d}x d^{d}y \sqrt{g_{x}} \sqrt{g_{y}}\, A_{\mu}(x)K^{\mu\nu}_{\delta}(x,y) A_{\nu}(y) \\
& +\frac{\mu^{4\delta}}{4!}\int d^{d}x_{1}\sqrt{g_{x_{1}}}\dots d^{d}x_{4}\sqrt{g_{x_{4}}}\,  A_{\mu_{1}}(x_{1})\dots A_{\mu_{4}}(x_{4})\Gamma^{\mu_{1}\dots\mu_{4}}(x_{1},\dots, x_{4})+\dots\bigg)\,,
\end{aligned}
\end{equation}
where $Z_{f}(\Delta)=e^{- \tr \spinid \, F_{f}(\Delta)}$ with $\tr \spinid = 4$ and $F_f(\Delta)$ is the free energy of a single complex component of a free Dirac fermion of dimension $\Delta$ \cite{Giombi:2014xxa, Fraser-Taliente:2025udk},
\begin{align}
F_f(\Delta) \equiv \int_{\frac{d}{2}}^{\Delta} du \, F_f'(u), \quad  F_f'(\Delta) \equiv +\frac{\pi}{\sin(\tfrac{\pi d}{2}) \Gamma(d+1)}\frac{2}{a_f(\Delta)a_f(d-\Delta)}\,, 
\label{eq:fermionF}
\end{align}
where $a_{f}(\Delta) \equiv \Gamma(\frac{d}{2}-\Delta+\frac{1}{2})/ \Gamma(\Delta+\frac{1}{2})$. We note that the term $\mu^{2\delta }A_{\mu}K^{\mu\nu}A_{\nu}$ exactly cancels the fermion bubble, and 
the three-point and all odd higher-point terms in $A_{\mu}$  are zero by Furry's theorem.  
Finally, we have for the four-point vertex:
\begin{align}
&\Gamma^{\mu_{1}\mu_{2}\mu_{3}\mu_{4}}(x_{1},x_{2},x_{3},x_{4}) \equiv \langle J^{\mu_{1}}(x_{1}) J^{\mu_{2}}(x_{2})J^{\mu_{3}}(x_{3})J^{\mu_{4}}(x_{4})\rangle_{0}^{\textrm{conn}}\,.
\end{align}
Since  $\textrm{Tr}\log(\gamma^{\mu}(\nabla_{\mu} +i\mu^{\delta}A_{\mu}))$ is gauge invariant, the effective action is gauge invariant, so we must have
\begin{align}
\nabla_{\mu}^{x_{1}} \Gamma^{\mu \mu_{2}\mu_{3}\mu_{4}}(x_{1},x_{2},x_{3},x_{4}) =0\,.
\end{align}

Following \cite{Klebanov:2011td, Giombi:2015haa} we proceed by splitting the gauge field into transverse and pure gauge parts:
\begin{align}
A_{\mu} = B_{\mu} +\partial_{\mu}\phi, \quad \nabla^{\mu}B_{\mu} = 0\,.
\end{align}
Using that 
\begin{align}
&DA_{\mu} = DB_{\mu} D(d\phi) = DB_{\mu} D'\phi \sqrt{\textrm{det}'(-\nabla^2)} ,\notag\\
&\textrm{vol}(G) = 2\pi \mu^{-\delta} \sqrt{\textrm{vol}(S^d)} \int D'\phi \,, \quad \textrm{vol}(S^{d})= \frac{2 \pi^{\frac{d+1}{2}} R^{d}}{\Gamma(\frac{d+1}{2})}\,,
\end{align}
where the prime means that the constant mode is not included, we find that partition function is
\begin{equation}
\begin{aligned}
Z =&  (Z_{f}(\tfrac{d-1}{2}))^{N_{f}}\frac{ \sqrt{\textrm{det}'(-\nabla^2)} }{2\pi \mu^{-\delta} \sqrt{\textrm{vol}(S^d)}} \int DB_{\mu} \exp\bigg(- \frac{N_{f}}{2}\int_{x,y} \, B_{\mu}(x)K^{\mu\nu}_{\delta}(x,y) B_{\nu}(y) \\
& +\frac{\mu^{4\delta}}{4!}\int_{x_{1},\dots,x_{4}}\,  B_{\mu_{1}}(x_{1})B_{\mu_{2}}(x_{2}) B_{\mu_{3}}(x_{3}) B_{\mu_{4}}(x_{4})\Gamma^{\mu_{1} \mu_{2} \mu_{3}\mu_{4}}(x_{1},\dots, x_{4})+\dots\bigg)\,,
\end{aligned}
\end{equation}
where $\int_{x} \equiv \int d^{d}x\sqrt{g_{x}}$ and the pure gauge field $\phi$ does not appear in the action (since the action is gauge invariant). In this form we can compute the $1/N_{f}$ expansion of the QED sphere partition function, and up to the $1/N_{f}$ term we have 
\begin{equation}
\begin{aligned}
Z =& (Z_{f}(\tfrac{d-1}{2}))^{N_{f}}\frac{ \sqrt{\textrm{det}'(-\nabla^2)} }{2\pi  \mu^{-\delta}\sqrt{\textrm{vol}(S^d)}} \Big(\textrm{det}_{T}\Big(\frac{N_{f} K^{\mu\nu}_{\delta}}{2\pi}\Big)\Big)^{-1/2} \\ 
&\times \exp\bigg(\frac{\mu^{4\delta}}{4!}\int_{x_{1},\dots, x_{4}} \langle B_{\mu_{1}}(x_{1}) \dots B_{\mu_{4}}(x_{4})\rangle \Gamma^{\mu_{1}\dots \mu_{4}}(x_{1}, \dots, x_{4})+\dots\bigg)\,,
\label{ZQEDfinal}
\end{aligned}
\end{equation}
where  the subscript \enquote{$T$} indicates that the determinant is taken on the space of transverse vector
fields and $\langle \dots \rangle$ means an average with respect to the free action of the $B_{\mu}$ field with the regularized kernel $K^{\mu\nu}_{\delta}$. Since the four-point vertex $\Gamma^{\mu_{1}\dots \mu_{4}}\propto N_{f}$ and the photon propagator $\langle B_{\mu} B_{\nu}\rangle \propto 1/N_{f}$, the expression in the exponent indeed represents the order $1/N_{f}$ term in the sphere free energy. There are no counterterms in the expression for the QED partition function (\ref{ZQEDfinal}), and therefore the integral in the exponent must be finite in the limit $\delta \to 0$. Indeed, we confirm it below by explicit computation. 

The large-$N_{f}$ sphere free energy can be written as
\begin{align}
F_{\textrm{QED}}(d) = N_{f} \tr \spinid\ F_f(\tfrac{d-1}{2}) + F_{0}(d) + \frac{1}{N_{f}}F_{1}(d) +\mathcal{O}(1/N_{f}^2)\,,
\end{align}
where the leading $N_{f}$ term is defined in (\ref{eq:fermionF}) and the $N_{f}^{0}$ and $1/N_{f}$ terms are
\begin{align}
&F_{0}(d) = \frac{1}{2}\log \textrm{det}_{T} \Big(\frac{N_{f} K^{\mu\nu}_{\delta}}{2\pi}\Big) - \frac{1}{2}\log \textrm{det}'(-\nabla^2) + \log\Big(2\pi \mu^{-\delta}\sqrt{\textrm{vol}(S^{d})}\Big)\,, \\
&\frac{F_{1}(d)}{N_{f}} = -\frac{\mu^{4\delta}}{4!}\int_{x_1,x_2,x_3,x_4}\ \langle B_{\mu_{1}}(x_{1})\dots B_{\mu_{4}}(x_{4})\rangle \Gamma^{\mu_{1}\mu_{2}\mu_{3}\mu_{4}}(x_{1},\dots ,x_{4})\,.
\end{align}
$F_{0}(d)$ was computed in \cite{Giombi:2015haa} and reads (we set $\delta = 0$)
\begin{align}
&F_{0}(d) = \frac{1}{2} \log \left(-\frac{N_{f}}{\sin(\pi d/2)}\right) -\frac{A_0(d)}{\sin \frac{\pi d}{2}}\,,
\end{align}
where the function $A_{0}(d)$  can be compactly written as
\begin{equation}
\begin{aligned}
    \frac{A_0(d)}{\sin \frac{\pi d}{2}} =& \int_{d/2}^{1} du \left(F_b'(u)- F_\text{vec}'(u)  + \frac{1}{2} \left(\psi(d-u -1)+\psi(u-1)\right)\right)  \\
&- \int_0^1 du \, \left(F_b'(u) -\frac{1}{2u}\right)  - \frac{1}{2} \log \left(\frac{(4\pi)^3 (d-2)}{4^{d}\Gamma \left(\frac{d-1}{2}\right) \Gamma \left(\frac{d+1}{2}\right)}\right)\,,
\end{aligned}
\end{equation}
where $\psi(x) = \Gamma'(x)/\Gamma(x)$ is the digamma function. 
Each of these integrals is finite by itself (the non-$F_i'$ terms in each serve to cancel divergences), and we have written them in terms of the derivative of the free energy of a free (scalar or vector) conformal field  \cite{Giombi:2014xxa, Fraser-Taliente:2025udk}
\begin{align}
     F_b'(\Delta) &\equiv -\frac{\pi}{\sin(\tfrac{\pi d}{2}) \Gamma(d+1)}\frac{1}{a(\Delta)a(d-\Delta)}, \quad a(\Delta) \equiv \frac{\Gamma(\frac{d}{2}-\Delta)}{\Gamma(\Delta)}\,,\\ 
    F_\mathrm{vec}'(\Delta) &\equiv -\frac{\pi}{\sin(\tfrac{\pi d}{2}) \Gamma(d+1)} \frac{d \Delta  (d-\Delta ) \Gamma (\Delta -1) \Gamma (d-\Delta -1)}{\Gamma (\dotwo-\Delta ) \Gamma (\Delta -\dotwo)}\,.
\end{align}

The $1/N_{f}$ term of the sphere free energy $F_{1}(d)$ is a sum of two Feynman diagrams 
and reads 
\begin{equation}
F_{1}(d) = I_{1} + I_{2} = \begin{tikzpicture}[scale=1.0, line cap=round, line join=round,baseline={(0,-\MathAxis pt)}]
\tikzset{
  midarrow/.style={
    postaction={
      decorate,
      decoration={
        markings,
        mark=at position 0.5 with {\arrow{Stealth}}
}}}}
\tikzset{boson/.style={decorate, decoration={
        complete sines,
        amplitude=1mm,
        segment length=2mm,
      }}} 
\begin{scope}
\coordinate (TL) at (-0.5, 0.5); 
\coordinate (BL) at (-0.5,-0.5); 
\coordinate (TR) at ( 0.5, 0.5);
\coordinate (BR) at ( 0.5,-0.5);

\draw[thick,midarrow] (TL) -- (TR);
\draw[thick,midarrow] (TR) -- (BR);
\draw[thick,midarrow] (BR) -- (BL);
\draw[thick,midarrow] (BL) -- (TL);
\draw[boson]
    (TL) .. controls ($(TL)+(-0.3,0)$) and ($(BL)+(-0.3,0)$) .. (BL);
\draw[boson] (TR) .. controls ($(TR)+(0.3,0)$) and ($(BR)+(0.3,0)$) .. (BR);
\node[right] at (1.05,0) {$+$};
\end{scope}

\begin{scope}[xshift=2.5cm]
    \coordinate (TL) at (-0.5, 0.5); 
    \coordinate (BL) at (-0.5,-0.5); 
    \coordinate (TR) at ( 0.5, 0.5); 
    \coordinate (BR) at ( 0.5,-0.5); 
  \draw[thick,midarrow] (TL) -- (TR);
\draw[thick,midarrow] (TR) -- (BR);
\draw[thick,midarrow] (BR) -- (BL);
\draw[thick,midarrow] (BL) -- (TL);
  \draw[boson] (BL) -- (TR);
  \draw[boson] (TL) -- (BR);
\end{scope}
\end{tikzpicture}\,, \label{F1I1I2}
\end{equation}
and $I_{1}$ and $I_{2}$  are explicitly
\begin{align}
I_{1} = \frac{\mu^{4\delta}}{2}\int_{x_{1}\dots x_{4}} \tr (\gamma^{\mu_{1}}S_{12}\gamma^{\mu_{2}}S_{23}\gamma^{\mu_{3}}S_{34}\gamma^{\mu_{4}}S_{41})D_{\mu_{1}\mu_{4}}(x_{1},x_{4})D_{\mu_{2}\mu_{3}}(x_{2},x_{3})\,, \label{I1def}\\
I_{2} = \frac{\mu^{4\delta}}{4}\int_{x_{1}\dots x_{4}} \tr (\gamma^{\mu_{1}}S_{12}\gamma^{\mu_{2}}S_{23}\gamma^{\mu_{3}}S_{34}\gamma^{\mu_{4}}S_{41})D_{\mu_{1}\mu_{3}}(x_{1},x_{3})D_{\mu_{2}\mu_{4}}(x_{2},x_{4})\,, \label{I2def}
\end{align}
where again $\int_{x}\equiv \int d^{d}x \sqrt{g_{x}}$, and $\gamma^{\mu}(x) = e^{\mu}_{a}(x)\gamma^{a}$ are the gamma matrices on the sphere, and $\gamma^{a}$ are the constant gamma matrices in flat space.
$S_{ij} \equiv S(x_{i},x_{j})$ is the fermionic propagator on the sphere, which can be obtained from the flat space one in (\ref{FermPropFlat}) and is given by 
\begin{align}
S(x, y) = -C_{\psi0 }\Omega(x)^{1/2}\Omega(y)^{1/2} \frac{\gamma^{a}(x-y)^{a}}{(s(x,y)^{2})^{d/2}} \,.
\end{align}
Finally $D_{\mu\nu}(x,y) = N_{f}\langle B_{\mu}(x)B_{\nu}(y)\rangle $ is the regulated photon propagator on the sphere:
\begin{align}
D_{\mu\nu}(x,y) = \sum_{\ell,m}\frac{1}{\lambda_{\delta, \ell}^{(1)}} Y^{(1)*}_{\mu, \ell m}(x)Y_{\nu, \ell m}^{(1)}(y)\,. \label{PhotProp0}
\end{align}
Since we can add longitudinal terms to the photon propagator without changing the final result, 
we show in Appendix \ref{AppPhotProp} that the expression (\ref{PhotProp0}) up to some longitudinal terms corresponds to
\begin{align}
D_{\mu\nu}(x,y) = -\frac{C_{A}}{2} \frac{\partial_{\mu}^{x}\partial_{\nu}^{y}(s^{2}(x,y))}{(s(x,y)^2)^{1-\delta}}, \quad C_{A} \equiv -\frac{2 \Gamma(d) \sin (\frac{\pi d}{2})}{ \tr \spinid\, \pi \Gamma(d/2)^2}\,.\label{PhotProp1}
\end{align}
We use the embedding space formalism and the Mellin-Barnes approach to compute the integrals $I_{1}$ and $I_{2}$, as discussed in Appendix \ref{AppCompI1I2}. Below we present the final result: 
\begin{equation}
F_{1}(d) = \frac{1}{4}C_{J1}(d) \,,
\label{F1finalRes}
\end{equation}
where $C_{J1}(d)$ reads 
\begin{align}
    C_{J1}(d) &= \eta_{m1}(d)\left(\frac{3d\, \Theta(d)}{8(d-1)} + \frac{1}{d}\right)(d-2), \quad \eta_{m1}(d) = -\frac{(d-1) \Gamma (d)}{2\Gamma(2-\dotwo) \Gamma(\dotwo +1) \Gamma(\dotwo)^2} \,, \label{CJ1answ}
\end{align}
and $\Theta(d) \equiv \psi'(d/2) - \psi'(1)$. Here $\eta_{m1}(d)$ is the electron (parity even) mass anomalous dimension\footnote{Note that in this paper we have $C_{J1}$ and $\eta_{m1}$ as the coefficients of $1/N_{f}$, whereas
those of e.g. \cite{Giombi:2016fct} are coefficients of $1/N$, with
$N = N_{f}\tr\spinid = 4N_{f}$. Hence these two are smaller by a factor of 4 for us.} \cite{Gracey:1993sn}
\begin{equation}
    \Delta_{\bar{\psi}_i \psi^i} = d-1 + \eta_{m1}(d)/N_{f} + O(1/N_{f}^{2}) \,,
\end{equation}
and $C_{J1}(d)$ represents the $1/N_{f}$ correction to the 
two-point function of the  $SU(N_{f})$ conserved currents  $J_\mu^{a} = i\bar{\psi}_i (t^a)\indices{^i_j} \gamma_\mu \psi^j$, given by \cite{Giombi:2016fct}
\begin{equation}
    \expval{J^a_\mu(x) J^b_\nu(0)} =  C_{J0} \left(1+ \frac{C_{J1}(d)}{N_{f}} + O(1/N_{f}^2)\right)  \frac{\delta_{\mu\nu} - 2 \frac{x_\mu x_\nu}{x^2}}{(x^{2})^{d-1}}\delta^{ab} \label{eq:SUNcurrent}\,,
\end{equation}
where we have normalized our hermitian generators such that $\tr(t^a t^b)=\delta^{ab}$.

The  result for $F_{1}(d)$ in \eqref{F1finalRes} at $d=3$ agrees with the result of \cite[(5.8)]{DiPietro:2019hqe}
\begin{equation}\label{eq:F-DPGLW}
F_{1} (d=3) = \frac{46}{9\pi^2}-\frac{1}{2}\,,
\end{equation}
which was obtained by taking free Maxwell theory on the 4d hemisphere $HS^4$, adding fermions on the $S^3$ boundary, and calculating the boundary free energy in the limit where the bulk decouples.
It also matches the $1/N_{f}$ correction in the $d=4-\epsilon$ expansion \cite[(4.18)]{Giombi:2015haa}: 
\begin{equation}
F_{1}(d=4-\epsilon) = \frac{9\epsilon}{32 } (1+ \epsilon(1-2\zeta_3)) + O(\epsilon^3)\,.
\end{equation}
Finally, in $d=2$ we find $F_{1}(d=2)=0$, which is in agreement with the exact result for $\tilde{F}_{\textrm{QED}}(d)\equiv -\sin(\pi d/2)F_{\textrm{QED}}(d)$, which gives
\begin{equation}
\tilde{F}_{\textrm{QED}}(d=2) = \frac{\pi}{6}(2N_f -1)  \label{eq:Fdeq2WZW}
\end{equation}
because in $d=2$ the theory is the level-$1$ $\SU(2N_f)$ WZW model with central charge $c=2N_f-1$ \cite{Witten:1983ar, Gepner:1984au, Affleck:1985wa}.

\begin{figure}[htbp]
    \centering
    \includegraphics[width=0.49\linewidth]{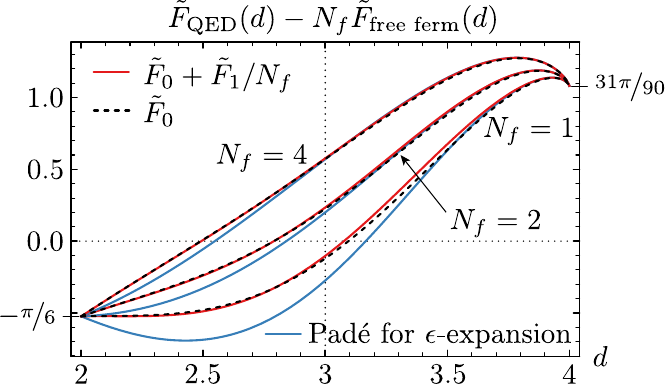}
    \hfill
    \includegraphics[width=0.46\linewidth]{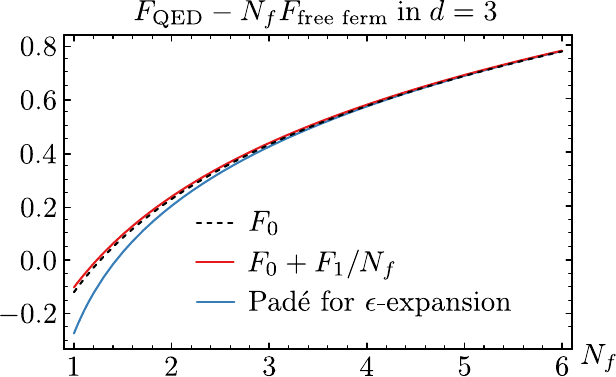}
    \caption{The left plot shows the QED sphere free energy  with the free-fermion part subtracted for $N_{f}=1,2$ and $4$ as a function of the dimension $d$.  The right plot shows the QED sphere free energy in $d=3$ as a function of $N_{f}$. In both plots, the blue lines represent the two-sided Pad\'{e} approximation of the $\epsilon$-expansion of the sphere free energy from \cite{Giombi:2015haa}.}
    \label{fig:PlotQEDFreeEenergy}
\end{figure}

In Figure~\ref{fig:PlotQEDFreeEenergy}, we plot the  large-$N_{f}$ sphere free energy of conformal QED with the free-fermion part subtracted,  together with the two-sided Pad\'{e} approximation obtained in \cite{Giombi:2015haa}. Here, $\tilde{F}_{\textrm{free ferm}}(d) \equiv 4 \tilde{F}_{f}(\frac{d-1}{2})$, where $F_{f}(\Delta)$ is defined in (\ref{eq:fermionF}). 
We see that the order-$1/N_{f}$ term is very small for all dimensions $2\leq d <4$ and that the large-$N_{f}$ result is very close to that of the $\epsilon$-expansion for $N_f \neq 1$. This suggests that these perturbative computations provide an accurate approximation to the exact value of the conformal QED sphere free energy.  We also note that, for $N_{f}\geq 2$, we have $F_{\textrm{QED}}> N_{f}F_{\textrm{free ferm}}$ in $d=3$. Thus, if one thinks of conformal QED as the IR fixed point of $N_{f}$ free Dirac fermions perturbed by the non-local quartic term obtained by integrating out the gauge field, then $F$ increases along the RG flow. This does not contradict the $F$-theorem, whose proof does not apply to non-local theories.

\section{Concluding Remarks} 
In this paper, we used the large-$N_{f}$ expansion to  compute the $1/N_{f}$ term in the sphere free energy of conformal QED$_{d}$ for arbitrary $d$. The result (\ref{F1finalRes}) is very simple and can, in fact, be obtained without the direct computation presented here. To see this, one notes that the diagrams in (\ref{F1I1I2}) for the $1/N_{f}$ term can be written as $-1/4$ times the integral of the photon propagator contracted with the order-$1/N_{f}$ diagrams for the two-point function of the $SU(N_{f})$ flavor current, computed in flat space \cite{Giombi:2016fct} and then Weyl-mapped to the sphere. The sum of these diagrams is proportional to the leading-order two-point function, with the relative coefficient $C_{J1}(d)$ in (\ref{CJ1answ}). One can show that the remaining integral, of the photon propagator contracted with the leading-order two-point function, is finite and equal to $-1$, which gives the result (\ref{F1finalRes}). It would be interesting to establish a similar relation at order $1/N_{f}^2$ and higher. In this case, the Feynman diagrams for the sphere free energy and for the flavor current are not directly proportional, and one has to be careful with the counterterms and with Weyl mapping the flat space results for the diagrams to the sphere.  It  would also be interesting to obtain a similar large-$N_{f}$ expansion for the sphere free energy of  scalar QED$_{d}$, where $C_{J}$, $C_{T}$ and other quantities were recently computed in the large-$N_{f}$ limit \cite{Guo:2026cjw, Guo:2026pbo}.

\acknowledgments

We are grateful to Simone Giombi, Christopher Herzog, Andrei Katsevich and Igor Klebanov for useful discussions.  We also thank Igor Klebanov
for valuable comments on the draft.  The work of LFT and GT was supported in part by the
DOE under Grant No. DE-SC001011 and by the Simons Foundation under Grant No. 994316. 
The major part of this work, including the computation of the Feynman diagrams, was completed around November 2025 without the use of AI. 
Later, AI tools (up to ChatGPT Astra 6.3 and Claude Opus 5.6) were used to help with writing and proofreading the draft and checking the computations.

\appendix

\section{Embedding space formalism and the photon and fermion propagators}
\label{AppPhotProp}

It is convenient to perform computations by describing the $d$-dimensional sphere by flat embedding coordinates $\eta_{a}$, $a=1,2,\dots, d+1$, satisfying $\eta_{a}\eta_{a}=R^2$ \cite{Adler:1972qq, Adler:1973ty,  Drummond:1975yc, Drummond:1977uy}. The relation between embedding space coordinates $\eta_{a}$ and stereographic coordinates $x^{\mu}$ of the sphere is 
\begin{align}
\eta_{\mu} = \Omega(x)\, x^{\mu}, \quad \mu=1,\dots,d, \quad \eta_{d+1} = \Omega(x)-R, \quad \Omega(x) \equiv \frac{2R}{1+x^{2}} \,,
\end{align}
and $|\eta(x)-\eta'(y)| = s(x,y)$ is the chordal distance. 
The tangential derivatives along the sphere read
\begin{align}
D_{a} = Q_{ab}(\eta)\frac{\partial}{\partial \eta_{b}}, \quad Q_{ab}(\eta) \equiv \delta_{ab}-\frac{\eta_{a}\eta_{b}}{R^2}\,,
\end{align}
where $Q_{ab}(\eta)$ is the tangential projection operator, so we have $\eta_{a}Q_{ab}(\eta)=0$.

Using the results in \cite{Drummond:1975yc, Drummond:1977uy}  we have the following decomposition 
\begin{align}
\frac{\delta_{ab}}{|\eta-\eta'|^{2\Delta}}= \sum_{\ell, m} \sum_{\kappa} g_{\ell}(\Delta)\mathcal{Y}^{(\kappa)}_{a, \ell m}(\eta)\mathcal{Y}^{(\kappa)*}_{b, \ell m}(\eta')\,, \label{BaseDec1}
\end{align}
where $\mathcal{Y}^{(\kappa)}_{a, \ell m}$ are the vector spherical harmonics in embedding space with
$\kappa = 1, -\ell, \ell +d-1$,  and $g_{\ell}(\Delta)$ is given by 
\begin{align}
g_{\ell}(\Delta) \equiv \pi^{d/2}(2R)^{d-2\Delta} \frac{\Gamma(\frac{d}{2}-\Delta)\Gamma(\ell +\Delta)}{\Gamma(\Delta)\Gamma(\ell+d-\Delta)}\,.
\end{align}
The vector spherical harmonics which correspond to $\kappa =  -\ell, \ell +d-1$ read \cite{ Drummond:1977uy}
\begin{align}
\mathcal{Y}^{(\kappa)}_{a, \ell m}(\eta) = 
\begin{cases}
\frac{R}{\sqrt{(\ell+1)(2\ell + d +1)}} \Big(D_{a}+\frac{\ell+1}{R^{2}}\eta_{a}\Big)Y_{\ell+1, m}(\eta), \quad \kappa = -\ell \\
\frac{R}{\sqrt{(\ell +d-2)(2\ell + d -3)}} \Big(D_{a}-\frac{\ell+d-2}{R^{2}}\eta_{a}\Big)Y_{\ell-1, m}(\eta), \quad \kappa = \ell + d -1
\end{cases} \label{LongHarm}
\end{align}
where $Y_{\ell m}(\eta)$ are the scalar spherical harmonics. 
Multiplying the equality (\ref{BaseDec1}) by $Q_{aa'}(\eta)$ and $Q_{bb'}(\eta')$ and using (\ref{LongHarm}) we obtain
\begin{align}
\frac{Q_{ac}(\eta)Q_{cb}(\eta')}{|\eta-\eta'|^{2\Delta}}=& \sum_{\ell, m} g_{\ell}(\Delta)\mathcal{Y}^{(1)}_{a, \ell m}(\eta)\mathcal{Y}^{(1)*}_{b, \ell m}(\eta')  + \sum_{\ell, m} g_{\ell}^{(0)}(\Delta) \mathcal{Y}^{(0)}_{a, \ell m}(\eta) \mathcal{Y}^{(0)*}_{b, \ell m}(\eta')\,,
\end{align}
where we used $Q_{ab}(\eta) \mathcal{Y}^{(1)}_{b, \ell m}(\eta)= \mathcal{Y}^{(1)}_{a, \ell m}(\eta)$ and introduced $\mathcal{Y}^{(0)}_{a, \ell m}(\eta)$ and $g_{\ell}^{(0)}(\Delta)$ as
\begin{align}
\mathcal{Y}^{(0)}_{a, \ell m}(\eta) \equiv \frac{R }{\sqrt{\ell(\ell + d- 1)}} D_{a} Y_{\ell m }(\eta),\quad 
g_{\ell}^{(0)}(\Delta) \equiv \frac{(\ell  +d-1)g_{\ell-1}(\Delta) +\ell g_{\ell+1}(\Delta) }{2\ell+d-1} \,.
\end{align}
The relation between the vector spherical harmonics in embedding space  and in stereographic coordinates is
\begin{align}
Y^{(s)}_{\mu, \ell m}(x) = \frac{\partial \eta_{a}}{\partial x^{\mu}}\mathcal{Y}^{(s)}_{a,\ell m}(\eta(x)), \quad s= 0,1\,.
\end{align}
Therefore we find 
\begin{equation}
\begin{aligned}
&\sum_{\ell, m} \left (g_{\ell}(\Delta)Y^{(1)}_{\mu, \ell m}(x) Y^{(1)*}_{\nu, \ell m}(y)  +
g^{(0)}_{\ell}(\Delta)Y^{(0)}_{\mu, \ell m}(x) Y^{(0)*}_{\nu, \ell m}(y)\right)
\\
&\qquad = \frac{\frac{\partial \eta_{a}}{\partial x^{\mu}}Q_{ac}(\eta)Q_{cb}(\eta')\frac{\partial \eta'_{b}}{\partial y^{\nu}}}{|\eta-\eta'|^{2\Delta}} = 
\frac{\frac{\partial \eta_{c}}{\partial x^{\mu}}\frac{\partial \eta'_{c}}{\partial y^{\nu}}}{|\eta-\eta'|^{2\Delta}} = -\frac{1}{2} \frac{\partial_{\mu}^{x}\partial_{\nu}^{y}(s(x,y)^2)}{(s(x,y)^2)^{\Delta}} \,, \label{Y1Y1relStereo}
\end{aligned}
\end{equation}
where we used that $\eta_{c}\eta'_{c}=R^2 - \frac{1}{2}s(x,y)^2$.
Finally, using that $\lambda_{\delta,\ell}^{(1)}$ in (\ref{lambdaReg}) obeys the relation 
\begin{align}
\frac{1}{\lambda_{\delta,\ell}^{(1)}} = C_{A}\, g_{\ell}(1-\delta), \quad
C_{A} \equiv \frac{4 \Gamma(1-\delta)\Gamma(d+\delta)}{\tr \spinid (2-d-\delta) \Gamma(\frac{d}{2})^{2}\Gamma(1-\delta-\frac{d}{2})\Gamma(\frac{d}{2}-1+\delta)}\,,
\end{align}
and noticing that we can add longitudinal terms to the photon propagator (\ref{PhotProp0})  without changing the result for the sum of all Feynman diagrams, we see that we can represent the photon propagator in embedding space as 
\begin{align}
D_{ab}(\eta, \eta') = C_{A}\frac{Q_{ac}(\eta)Q_{cb}(\eta')}{|\eta-\eta'|^{2(1-\delta)}}\,, \label{PhotEmb}
\end{align}
where in the constant $C_{A}$ we can safely take the $\delta \to 0$ limit  and obtain\footnote{We are allowed to set $\delta =0$ in the constant $C_{A}$ because, as we noted before, there are no counterterms in the computation of the sphere free energy and thus at each order in the $1/N_{f}$ expansion the sum of all Feynman diagrams must be free of $1/\delta$ divergences. }
\begin{align}
C_{A} = -\frac{2 \Gamma(d) \sin (\frac{\pi d}{2})}{ \tr \spinid\, \pi \Gamma(d/2)^2}\,, \label{CAdef2}
\end{align}
where $\tr \spinid= 4$. Using the equality (\ref{Y1Y1relStereo}) we obtain the expression (\ref{PhotProp1}) for the photon propagator in stereographic coordinates.

In order to deal with fermions in embedding space we introduce $4\times 4$ constant gamma matrices  $\alpha_a$, with $a=1,2,\dots, d+1$, defined by  $\alpha_{\mu}=\gamma_{\mu}$ for $\mu=1,\dots, d$, where $\gamma_\mu=\gamma^{\mu}$ are the flat space constant gamma matrices, and $\alpha_{d+1}$ satisfies $\{\alpha_{d+1},\gamma_{\mu} \}=0$ and $\alpha_{d+1}^2 = \spinid$. Therefore we have $\{\alpha_{a}, \alpha_b\} = 2\delta_{ab}$ with $a,b = 1,\dots, d+1$ and thus $\alpha_{a}\alpha_{a}=(d+1) \spinid$, with $\tr \spinid = 4$.

Now defining the unitary matrix $U(x)$ as follows \cite{Drummond:1977uy}
\begin{align}
U(x) \equiv \frac{1+x^{\mu}\gamma_{\mu} \alpha_{d+1}}{\sqrt{1+x^2}} , \quad 
U^{-1}(x) = \frac{1-x^{\mu}\gamma_{\mu} \alpha_{d+1}}{\sqrt{1+x^2}} 
\end{align}
one can show that 
\begin{align}
\gamma^{\mu}(x)= g^{\mu\nu}(x) \frac{\partial \eta_{a}}{\partial x^{\nu}} U^{-1}(x)\alpha_{a} U(x), \quad S(x,y)= U^{-1}(x) \, S(\eta(x),\eta'(y))\, U(y)\,, \label{StereoEmbeddRel}
\end{align}
where $\gamma^{\mu}(x)= e^{\mu}_{a}(x)\gamma^{a}=\Omega^{-1}(x)\gamma_{\mu}$ are the gamma matrices on the sphere in stereographic coordinates, $g^{\mu\nu}(x)=\Omega^{-2}(x)\delta^{\mu\nu}$, and $S(\eta, \eta')$ is the fermionic propagator in the embedding coordinates 
\begin{align}
S(\eta, \eta')\equiv -C_{\psi0} \frac{\alpha_{a}(\eta-\eta')_{a}}{|\eta-\eta'|^{d}}, \quad C_{\psi0} \equiv \frac{\Gamma(\frac{d}{2})}{2\pi^{d/2}}\,. \label{SPropEmb}
\end{align}
In order to derive the relations in (\ref{StereoEmbeddRel}) it is convenient to use the identities 
\begin{align}
U(x) \alpha_{d+1}U^{-1}(x) = \frac{1}{R}\alpha_{a}\eta_{a}(x)\,, \quad [\alpha_{d+1}, \frac{\partial U^{-1}(x)}{\partial x^{\mu}}U(x)] = \frac{\Omega(x)}{R}\gamma_\mu \,,
\end{align}
and $[\alpha_{d+1}, U^{-1}(x)U(y)] = \frac{1}{R}\sqrt{\Omega(x)\Omega(y)}\gamma_{\mu}(x-y)^{\mu}$.

\section{Computation of the integrals \texorpdfstring{$I_{1}$ and $I_{2}$}{I\_1 and I\_2}}
\label{AppCompI1I2}
To compute the integrals $I_{1}$ and $I_{2}$ defined in (\ref{I1def}) and (\ref{I2def}) we  first would like to represent their integrands as a sum over products of chordal distances $s(x_{i},x_{j})$ to some powers. Schematically, the integrals $I_{1}$ and $I_{2}$ can be written as 
\begin{align}
I = \sum_{\vec{b}} c_{\vec{b}} I_{\vec{b}}, \quad I_{\vec{b}}=\int  \frac{d^{d}x_{1}\sqrt{g_{x_{1}}}\dots d^{d}x_{4}\sqrt{g_{x_{4}}}}{s(x_{1},x_{2})^{2b_{12}}s(x_{1},x_{3})^{2b_{13}}s(x_{1},x_{4})^{2b_{14}}\dots s(x_{3},x_{4})^{2b_{34}}}\,, \label{FormForI}
\end{align}
where the sum runs over different vectors of powers $\vec{b}=(b_{12},b_{13},\dots, b_{34})$ and $c_{\vec{b}}$ are coefficients, where each of them includes the factor $\tr \spinid\,(C_{\psi 0})^4(C_{A})^2$ from the two-point constants defined in  (\ref{CAdef2}) and (\ref{SPropEmb}) and the trace of gamma matrices. In order to obtain the integrals $I_{1}$ and $I_{2}$ in the form of (\ref{FormForI}) it is convenient to work in the embedding space discussed in Appendix \ref{AppPhotProp}.  Using the relations in (\ref{StereoEmbeddRel}) and  
\begin{align}
 D_{\mu\nu}(x,y) = \frac{\partial \eta_{a}}{\partial x^{\mu}}\frac{\partial \eta'_{b}}{\partial y^{\nu}}D_{ab}(\eta,\eta')
\end{align}
we can rewrite the integral $I_{1}$ (and similarly $I_{2}$) as 
\begin{equation}
\begin{aligned}
I_{1} = &\frac{\mu^{4\delta}}{2}\int  d^{d}\eta_{1}\dots d^{d}\eta_{4}\, \tr\left(\alpha_{a_{1}}S(\eta_{1},\eta_{2})\alpha_{a_{2}}S(\eta_{2},\eta_{3})\alpha_{a_{3}}S(\eta_{3},\eta_{4})\alpha_{a_{4}}S(\eta_{4},\eta_{1})\right) \\
& \times D_{b_{1}b_{4}}(\eta_{1},\eta_{4})D_{b_{2}b_{3}}(\eta_{2},\eta_{3})Q_{a_{1}b_{1}}(\eta_{1})Q_{a_{2}b_{2}}(\eta_{2})Q_{a_{3}b_{3}}(\eta_{3})Q_{a_{4}b_{4}}(\eta_{4})\,, \label{I1resEmb}
\end{aligned}
\end{equation}
where $d^{d}\eta = d^{d}x \sqrt{g_{x}}$ and we used 
\begin{align}
g^{\mu\nu}(x) \frac{\partial \eta_a}{\partial x^{\mu}} \frac{\partial \eta_{b}}{\partial x^{\nu}} = Q_{ab}(\eta)\,.
\end{align}
We can further simplify (\ref{I1resEmb}) using the equality for the photon propagator (\ref{PhotEmb})
\begin{align}
Q_{aa'}(\eta)D_{a'b'}(\eta,\eta')Q_{bb'}(\eta')=D_{ab}(\eta,\eta')\,,
\end{align}
since the tangential projection operator $Q_{ab}(\eta)$ satisfies $Q_{ab}(\eta)Q_{bc}(\eta)=Q_{ac}(\eta)$. Finally, taking the trace over the gamma matrices in (\ref{I1resEmb}), contracting the indices and 
using that $\eta_{i}\cdot \eta_{j} = R^2 - \frac{1}{2}|\eta_{i}-\eta_{j}|^2$ we can bring the integral $I_{1}$ and similarly $I_{2}$ to the form (\ref{FormForI}). The integral $I_{1}$ consists of $9$ terms of the form $I_{\vec{b}}$ and $I_{2}$ consists of $13$ such terms. 

Using the technique discussed in  Appendix B of \cite{Fei:2015oha} we can bring  an integral $I_{\vec{b}}$ of the form (\ref{FormForI}) to the following Mellin-Barnes form:
\begin{equation}
\begin{aligned}
I_{\vec{b}}=& \frac{\pi^{\frac{d+1}{2}} (2R)^{4d-2\sum_{i<j}b_{ij}}}{2^{d-1}\Gamma(\frac{d+1}{2})}\int_{-i\infty}^{i \infty} \frac{dz_{1}dz_{2}dz_{3}}{(2\pi i)^3}\Gamma_{2}(d-b_{12}-b_{13}-b_{14},b_{12},b_{13} |z_{1},z_{2},z_{3}) \\
& \qquad \times \Gamma_{0}(d-b_{12}-b_{23}-b_{24}-z_{1},d-b_{13}-b_{23}-b_{34}-z_{2},b_{23}-z_{3})\,,
\end{aligned}
\end{equation}
where the functions $\Gamma_{0}(a_{1},a_{2},b)$ and $\Gamma_{2}(a,b_{1},b_{2}|z_{1},z_{2},z_{3})$ are 
\begin{align}
\Gamma_{0}(a_{1},a_{2},b)= \frac{\pi^{d}}{\Gamma(\frac{d}{2})} \frac{\Gamma(\frac{d}{2}-b)\Gamma(a_{1}+b-\frac{d}{2})\Gamma(a_{2}+b-\frac{d}{2})\Gamma(a_{1}+a_{2}+b-d)}{\Gamma(a_{1})\Gamma(a_{2})\Gamma(a_{1}+a_{2}+2b -d)}
\end{align}
and 
\begin{equation}
\begin{aligned}
\Gamma_{2}(a,b_{1},b_{2}|z_{1},z_{2},z_{3}) =& \frac{\pi^{\frac{d}{2}}\prod_{i=1}^{3}\Gamma(-z_{i})\Gamma(a+b_{1}+b_{2}-\frac{d}{2}+\sum_{i=1}^{3}z_{i})}{\Gamma(a)\Gamma(b_{1})\Gamma(b_{2})\Gamma(d-a-b_{1}-b_{2})}\Gamma(b_{1}+z_{1}+z_{3})\\
& \times \Gamma(b_{2}+z_{2}+z_{3})\Gamma(d-a-2b_{1}-2b_{2}-z_{1}-z_{2}-2z_{3})\,.
\end{aligned}
\end{equation}
Finally, to compute the Mellin-Barnes integrals $I_{\vec{b}}$ one can use the MB \lstinline|Mathematica| packages \cite{Czakon:2005rk, Smirnov:2009up}.  We  had to introduce an additional artificial regulator $\delta'$  for each Mellin-Barnes integral $I_{\vec{b}}$ by shifting all the powers $b_{ij} \to b_{ij}+\delta'$. Then some integrals $I_{\vec{b}}$ have $1/(\delta')^2$ and $1/\delta'$ divergences. 
After taking the sum of all the $I_{\vec{b}}$ integrals in $I_{1}$ and $I_{2}$, we find that the divergences in $\delta'$ cancel and the limit $\delta' \to 0$ (obviously taken before the limit $\delta \to 0$) is finite. 
The resulting integrals $I_{1}$ and $I_{2}$ have $1/\delta$ and $\log\mu$ terms,
but with opposite coefficients, so that their sum $F_{1}(d)=I_{1}+I_{2}$ in (\ref{F1I1I2}) is free of divergences as expected. 
These integrals are individually gauge-dependent, and in the gauge \eqref{PhotEmb} we find
\begin{align}
    I_1 &= -C_A\left(\mathcal{I}(d)+\frac{\Theta(d)}{4} + \mathcal{O}(\delta)\right), \quad I_2 = C_A\left(\mathcal{I}(d)- \frac{\Theta(d)}{8}-\frac{d-1}{d^2} + \mathcal{O}(\delta)\right),\\
    \mathcal{I}(d) &\equiv \frac{d-2}{2d} \left(\frac{1}{\delta}+4\log(2\mu R)+2\psi(1-\dotwo)-2\psi(1) + \frac{5}{d} - \frac32\right),
\end{align}
with $C_A$ as defined in \eqref{CAdef2} and  $\Theta(d) \equiv \psi'(d/2) - \psi'(1)$. The sum is gauge independent, and yields the main result
\begin{equation}
    F_1(d) = -C_A \left(\frac{3\Theta(d)}{8}+\frac{d-1}{d^2}\right) = \frac{1}{4} C_{J1}(d)\,.
\end{equation}

\bibliographystyle{JHEP}
\bibliography{refs_new.bib}

\end{document}